\documentclass[12pt]{article}

\usepackage[a4paper,margin=2.5cm]{geometry}
\usepackage{url}

\usepackage{microtype}        
\usepackage{amsmath,amssymb,mathtools}
\usepackage{array}
\usepackage{graphicx}
\usepackage{authblk}
\usepackage[numbers,sort&compress]{natbib}
\usepackage[colorlinks=true,allcolors=blue]{hyperref}
\usepackage{orcidlink}
\usepackage{upgreek}
\usepackage{caption}
\usepackage{subcaption}
\newcolumntype{C}[1]{>{\centering\arraybackslash}m{#1}}
\AddToHook{env/thebibliography/begin}{\let\newline\relax\def\urlprefix#1#2{}}

\begin{document}

\title{Visualization of the Sill distribution extended to all partial waves}

\author[1,$\dagger$]{Krzysztof Kyzio\l \, \orcidlink{0000-0002-9290-3607}}
\affil[1]{Institute of Physics, Jan Kochanowski University, Kielce, Poland}
\affil[$\dagger$]{\upshape email: \texttt{krzysztof.kyziol@ujk.edu.pl}}
\maketitle

\begin{abstract}
    In high-energy physics, the description of resonances is commonly based on the relativistic Breit-Wigner spectral function. Despite its phenomenological success for a great variety of unstable systems, it fails when it comes to near-threshold resonances. In such cases, the Sill distribution is a possible alternative that incorporates the correct threshold behaviour and fulfils normalization. However, in its original form, it can be applied only to s-wave decays. Its extension to other partial waves was recently put forward; here, some notable features of the corresponding spectral functions are presented. 
\end{abstract}
\section{Introduction}
\label{intro}
In quantum mechanics (QM) and in quantum field theory (QFT), one often deals with short-lived unstable particles (resonances) that cannot be regarded as eigenstates of the underlying Hamiltonian operator \cite{ghirardi}. Hence, such states do not possess a definite energy, and the description of the system is possible only in terms of the corresponding energy distribution. In high-energy physics, a successful phenomenological model for the energy distribution of a resonance is represented by the relativistic Breit-Wigner spectral function \cite{Breit:1936zzb,Jackson:1964zd}:
\begin{equation}
    \label{eq:rBW_distribution}
    \rho_{\mathrm{rBW}}(s) = \frac{1}{\pi} \frac{M_{\mathrm{rBW}} \, \Gamma _{\mathrm{rBW}}}{(s-M_{\mathrm{rBW}}^2)^2+M_{\mathrm{rBW}}^2\Gamma _{\mathrm{rBW}}^2} \; ,
\end{equation}
with $M_{\mathrm{rBW}}$ and $\Gamma _{\mathrm{rBW}}$ as, respectively, the center and the width of the distribution. Moreover, $s = p_{\mu}p^{\mu}=E^2$ is the square of the total energy $E$ in the centre-of-mass reference frame. However, the model expressed in terms of Eq. (\ref{eq:rBW_distribution}) has severe limitations \cite{FLATTE1976228,Baru:2004xg}, the most significant being the lack of a lower energy threshold $s_{\mathrm{th}}$; namely, the (relativistic) Breit-Wigner function extends from $-\infty$ to $\infty$, which is clearly unphysical for $s<s_{\mathrm{th}} \geq 0$. 
A relatively simple model that includes the threshold while retaining the correct normalization is the so-called Sill distribution \cite{Giacosa:2021mbz,Giacosa:2023xti}, expressed by:
\begin{equation}
    \label{eq:Sill_distribution}
    \rho_{\mathrm{Sill}}(s)= \frac{\widetilde{\Gamma}\sqrt{s-s_{\mathrm{th}}}}{\pi} \frac{1}{(s-M_{\mathrm{Sill}}^2)^2+\widetilde{\Gamma}^{\,2}(s-s_{\mathrm{th}})} \theta(s-s_{\mathrm{th}}) \; .
\end{equation}
The additional parameter $s_{\mathrm{th}}$ represents the minimal squared invariant mass of the system determined by the rest masses of the decay products ($s_{\mathrm{th}}=(m_A+m_B)^2$ for $R\rightarrow AB$). This model also ensures the proper threshold behaviour known from scattering theory \cite{Wigner:1948zz, Sakurai_Napolitano_2020}. The Sill distribution was already used in several theoretical studies \cite{Winney_Sill_theory, Yildirim:2023znd_Sill_theory, valentina_Sill_theory} as well as experimental analyses by ALICE and NA61/SHINE collaborations \cite{NA61SHINE:2023azp,ALICE:2025byl,ALICE:2025aur}. Close to the threshold of a two-body decay into massive
particles, the phase shift, together with the scattering amplitude and the spectral function, is proportional to the appropriate power of the three-momentum $k=|\vec{k}_A|=|\vec{k}_B|$ of each outgoing particle:
\begin{equation}
    \label{eq:threshold_effect}
    \delta \propto k^{2\ell +1} \; .
\end{equation}
Therefore,  the Sill distribution can be applied to systems decaying without any transfer of total orbital angular momentum ($\Delta \ell = 0$). However, a complete framework requires the inclusion of the other remaining partial waves. The generalization of the Sill distribution to higher partial
waves was recently presented in Ref. \cite{Kyziol:2026cjo}.
In the following sections, we focus on its visualization
and comparison with other approaches.

\section{P-wave Sill distribution}
\label{sec-1}
\begin{figure}[!htb]
    \centering
    \begin{subfigure}[t]{0.45\textwidth}
        \includegraphics[width=1\linewidth]{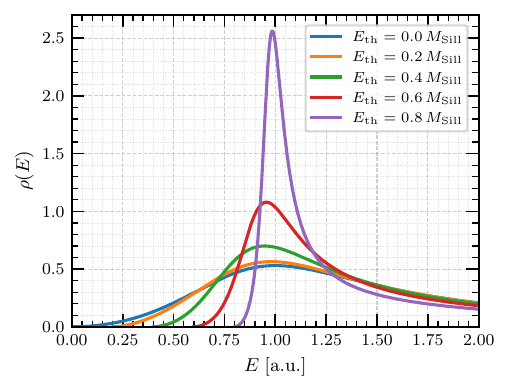}
        \caption{Dependence of the spectral function on the threshold energy $E_{\mathrm{th}}$ --  $\widetilde{\Gamma} = 1.2 \, M_{\mathrm{Sill}}$, $E_0 = 0$, and $M_{\mathrm{Sill}} = 1$.}
        \label{fig:p_wave_threshold_dependence}
    \end{subfigure}
    \begin{subfigure}[t]{0.45\textwidth}
        \includegraphics[width=0.99\linewidth]{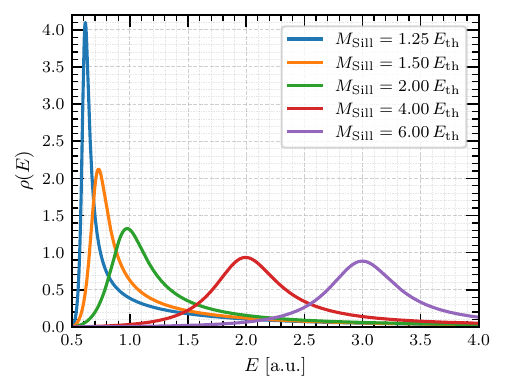}
        \caption{Dependence of the spectral function on the mass parameter $M_{\mathrm{Sill}}$ -- $\widetilde{\Gamma} = 1.5 \, E_{\mathrm{th}}$, $E_0 = 0$, and $E_{\mathrm{th}} = 0.5$.}
        \label{fig:p_wave_mass_dependence}
    \end{subfigure}
    \par\vspace{0.2em}
    \begin{subfigure}[t]{0.45\textwidth}
        \includegraphics[width=0.97\linewidth]{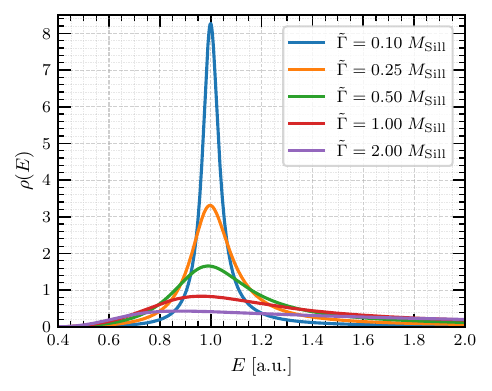}
        \caption{Dependence of the spectral function on the asymptotic decay width parameter $\widetilde{\Gamma}$ -- $E_{\mathrm{th}} = 0.4 \, M_{\mathrm{Sill}}$, $E_0 =0 $, and $M_{\mathrm{Sill}} = 1$.}
        \label{fig:p_wave_gamma_dependence}
    \end{subfigure}
    \begin{subfigure}[t]{0.45\textwidth}
        \includegraphics[width=1\linewidth]{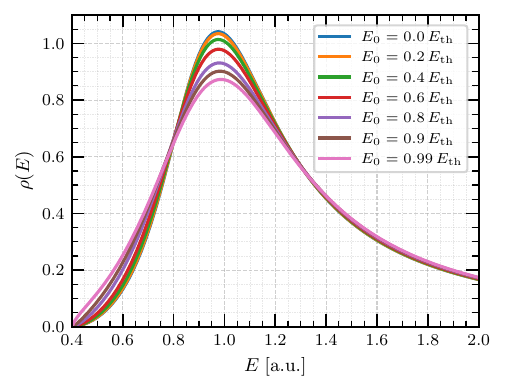}
        \caption{Dependence of the spectral function on the $E_0$ parameter -- $E_{\mathrm{th}} = 0.4 \, M_{\mathrm{Sill}}$, $\widetilde{\Gamma} = 0.8 \, M_{\mathrm{Sill}}$, and $M_{\mathrm{Sill}} = 1$.}
        \label{fig:p_wave_s0_dependence}
    \end{subfigure}
    \caption{Interpretation of the spectral function's parameters.}
    \label{fig:p_wave_Sill}
\end{figure}

The p-wave with $\Delta \ell = 1$ is the simplest case with nonzero angular momentum. The construction of the corresponding spectral function, carried out in Ref. \cite{Kyziol:2026cjo}, reads:
\begin{equation}
\label{eq:p_wave_Sill_distribution}
    \rho_{\mathrm{Sill}}^{(p)}(s) = \frac{1}{\pi}\frac{\frac{\widetilde{\Gamma}(s-s_{\mathrm{th}})^{3/2}}{s-s_0}}{\left(s-M_{\mathrm{Sill}}^2-\frac{\widetilde{\Gamma}\left( s_{\mathrm{th}}-s_0 \right) ^{3/2}}{s-s_0}+\frac{\widetilde{\Gamma} \left( s_{\mathrm{th}}-s_0 \right) ^{3/2}}{M^2_{\mathrm{Sill}}-s_0} \right)^2 + \left( \frac{\widetilde{\Gamma}(s-s_{\mathrm{th}})^{3/2}}{s-s_0} \right) ^2} \, \theta(s-s_{\mathrm{th}}) \; .
\end{equation}
The same distribution may be expressed in terms of energy $E$ by substituting $s=E^2$, $s_\mathrm{th} = E_{\mathrm{th}}^2$, and $s_\mathrm{0} = E_{\mathrm{0}}^2$. In this case, the additional factor $2E$ enters the formula since $\mathrm{d}s = 2E\mathrm{d}E$. The p-wave Sill is normalised to unity for all parameter choices and includes an additional parameter $s_0<s_{\mathrm{th}}$. Its physical interpretation is discussed below. In Fig. \ref{fig:p_wave_Sill} the basic features of the p-wave Sill distribution are presented. \smallskip \newline
The parameter $\widetilde{\Gamma}$,  unlike in the case of the Breit-Wigner spectral function, cannot be regarded as a constant decay width. In this approach, the decay width is a function that depends on the value of the squared invariant mass $s$ and tends to $\widetilde{\Gamma}$ at large energies, thus regaining the original meaning. However, the decay width calculated at the mass value may be heavily influenced by threshold effects -- see Figs. \ref{fig:p_wave_threshold_dependence}, and \ref{fig:p_wave_mass_dependence}. 

\smallskip
\noindent On the other hand, the interpretation of the mass parameter $M_{\mathrm{Sill}}$ as the maximum of the distribution remains unchanged. However, the position of the maximum can also be significantly influenced by large values of $\widetilde{\Gamma}$, as visible in Fig. \ref{fig:p_wave_gamma_dependence}. The additional parameter $E_0=\sqrt{s_0}$ controls the energy dependence of the spectral function in the vicinity of the threshold. In this formalism, the factor $1/(s-s_0)$ plays a role analogous to that of the Blatt-Weisskopf barrier factors \cite{Blatt:1952ije, Hippel:PhysRevD.5.624,Hanhart:2023fud,ParticleDataGroup:2026mpi}: it modifies the energy dependence of the decay width
while preserving the correct threshold behaviour and preventing an excessively fast increase at large energies. In particular, for two decay products of equal mass, one has $s-s_0=4(k^2+k_0^2)$, with $k_0^2=(s_{\mathrm{th}}-s_0)/4$. The impact of $E_0$ on the shape of the spectral function at low-energies is clearly demonstrated in Fig. \ref{fig:p_wave_s0_dependence}. As the value of $E_0$ increases, the threshold contribution becomes more pronounced, but it does not affect the behaviour of the distribution at large energies. Therefore, the interpretation of $\widetilde{\Gamma}$ as the asymptotic value of the decay width remains valid.

\section{The Sill distribution and the angular momentum $\ell$}
\label{sec-2}
\begin{figure}[!htbp]
    \centering
    \begin{subfigure}[t]{0.45\textwidth}
        \includegraphics[width=0.98\linewidth]{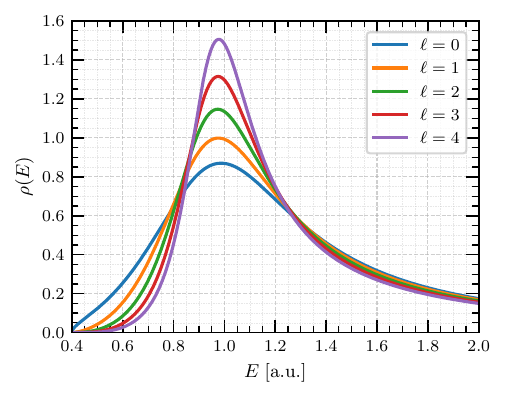}
        \caption{Spectral functions corresponding to different partial waves -- $E_{\mathrm{th}} = 0.4 \, M_{\mathrm{Sill}}$, $\widetilde{\Gamma} = 0.8 \, M_{\mathrm{Sill}}$, $E_0 = 0.2 \, M_{\mathrm{Sill}}$, and $M_{\mathrm{Sill}} = 1$.}
        \label{fig:lth_wave_angular_momentum}
    \end{subfigure}
    \begin{subfigure}[t]{0.45\textwidth}
        \includegraphics[width=1\linewidth]{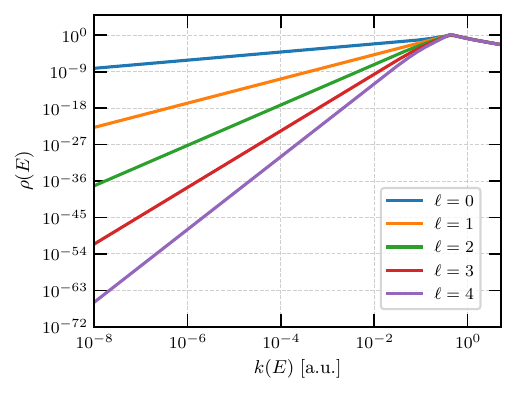}
        \caption{Spectral functions and the threshold behaviour -- $E_{\mathrm{th}} = 0.4 \, M_{\mathrm{Sill}}$, $\widetilde{\Gamma} = 0.8 \, M_{\mathrm{Sill}}$, $E_0 = 0.2 \, M_{\mathrm{Sill}}$, $m_A = 0.3 \, M_{\mathrm{Sill}}$, $m_B = 0.1 \, M_{\mathrm{Sill}}$, and $M_{\mathrm{Sill}} = 1$.}
        \label{fig:lth_wave_angular_momentum_threshold}
    \end{subfigure}
    \begin{subfigure}[t]{0.45\textwidth}
        \includegraphics[width=1\linewidth]{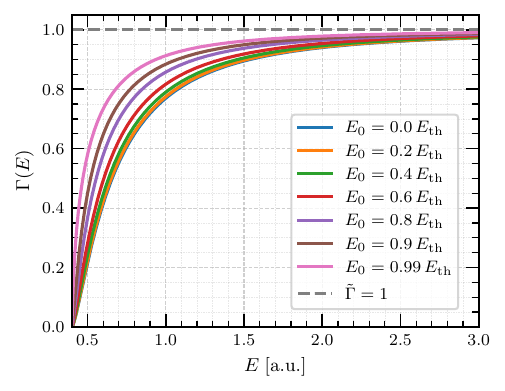}
        \caption{Dependence of the decay width function on $E_0$ parameter -- $E_{\mathrm{th}} = 0.4 \, M_{\mathrm{Sill}}$, $\widetilde{\Gamma} = M_{\mathrm{Sill}}$, $\ell =1$, and $M_{\mathrm{Sill}} = 1$.}
        \label{fig:p_wave_decay_width_E0}
    \end{subfigure}
    \begin{subfigure}[t]{0.45\textwidth}
        \includegraphics[width=0.99\linewidth]{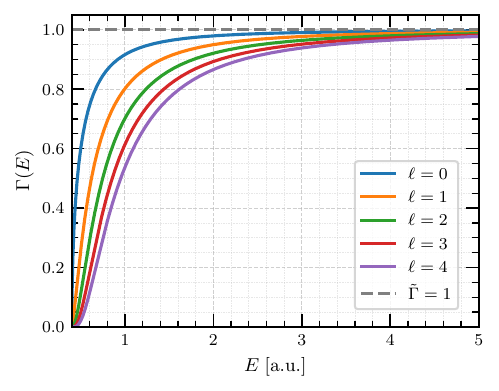}
        \caption{Dependence of the decay width function on angular momentum $\ell$ -- $E_{\mathrm{th}} = 0.4 \, M_{\mathrm{Sill}}$, $\widetilde{\Gamma} = M_{\mathrm{Sill}}$, $E_0 = 0.2 \, M_{\mathrm{Sill}}$, and $M_{\mathrm{Sill}} = 1$.}
        \label{fig:lth_wave_angular_momentum_decay_width}
    \end{subfigure}
    \caption{Sill distribution for higher partial waves.}
    \label{fig:lth_wave_Sill}
\end{figure}

The extension to higher partial waves is also possible, but the analytical structure becomes more and more complicated with increasing $\ell$. In general, following for definiteness the (relativistic) Lee-Friedrichs model \cite{friedrichs1948, Lee:1954iq, Zhou:2020vnz,Giacosa:2021hgl}, the spectral function takes the form:
\begin{equation}
    \rho _{\mathrm{Sill}} ^{(\ell)} (s) = \frac{\Im [\Pi _{\ell} (s)]}{\pi}\frac{1}{(s-M_{\mathrm{Sill}}^2+\Re [\Pi _{\ell} (s)]-\Re [\Pi _{\ell} (M_{\mathrm{Sill}}^2)])^2 + (\Im [\Pi _{\ell} (s)])^2} \; ,
\end{equation}
where $\Pi _{\ell} (s)$ denotes the self-energy function for a given $\ell$. The convention from Ref. \cite{Kyziol:2026cjo} is adopted here: $M_{\mathrm{Sill}}$ corresponds to the maximum of the spectral function. In the case of the Sill distribution, its imaginary part is directly modelled by taking the threshold behaviour (see Eq. (\ref{eq:threshold_effect})) into account:
\begin{equation}
    \label{eq:self-energy_function_imaginary_part}
    \Im \left[\Pi _{\ell}(s)\right]
    =
    \frac{\widetilde{\Gamma}
    \left(s-s_{\mathrm{th}}\right)^{\ell+1/2}}
    {\left(s-s_0\right)^{\ell}} \, \theta(s-s_{\mathrm{th}}) \; .
\end{equation}
The real part of $\Pi_\ell(s)$ is obtained via dispersion
relations \cite{deL.Kronig:26}. For $\ell>0$, the analytic
continuation of the expression used to model the imaginary
part generates an unphysical pole at $s=s_0$. The
corresponding additional terms in the real part ensure
the cancellation of this pole in the full self-energy
function, thus preserving its proper analytical structure.
For $s>s_{\mathrm{th}}$, the resulting real part can be
expressed as the following sum (for details, see
Ref. \cite{Kyziol:2026cjo}):
\begin{equation}
    \label{eq:self-energy_real_part}
    \Re \left[ \Pi _{\ell}(s) \right] = \widetilde{\Gamma} \sum_{n=0}^{\ell -1} \binom{\ell + \frac{1}{2}}{n} \left( -1 \right) ^{\ell - n} \left[ \frac{\left( s_{\mathrm{th}}-s_0 \right) ^{\ell - n +1/2}}{\left( s-s_0 \right) ^{\ell - n}} \right] \; .
\end{equation} 
The impact of the orbital angular momentum $\ell$ on the shape of the distribution is presented in Fig. \ref{fig:lth_wave_angular_momentum}.
As expected, for smaller values of $\ell$, the threshold is more pronounced at the expense of the maximum. At large energies, for the same parameter values, all distributions reproduce the same asymptotic limit. On the other hand, at low energies, the threshold behaviour is better visualised on log-log scale. Taking advantage of the fact that, close to the threshold,
both the phase shift and the spectral function
$\rho_{\mathrm{Sill}}^{(\ell)}(E)$ exhibit the same
momentum dependence, Eq. (\ref{eq:threshold_effect})
implies:
\begin{equation}
    \label{eq:threshold_effects_log}
    \ln \left[ \rho_{\mathrm{Sill}}^{(\ell)} (E) \right] = (2\ell +1) \ln \left[ k(E) \right] +\mathrm{const.} \; ,
\end{equation}
where the centre-of-mass three-momentum $k$, for two-body decays, is determined by the squared invariant mass $s$ and the masses ($m_A$, $m_B$) of the decay products. For details, see e.g. Ref. \cite{ParticleDataGroup:2026mpi}. Hence, on that scale, the function expressed in terms of Eq. (\ref{eq:threshold_effects_log}) is linear and its slope increases with angular momentum $\ell$ - both these features are clearly visible in Fig. \ref{fig:lth_wave_angular_momentum_threshold}. Last but not least, the dependence of the decay width function $\Gamma (s)$, defined by $\sqrt{s} \,\Gamma(s) = \Im [\Pi _{\ell}(s)] $, on the values of $s_0$ and the total orbital angular momentum $\ell$ is visualised in Figs. \ref{fig:p_wave_decay_width_E0}, and \ref{fig:lth_wave_angular_momentum_decay_width}.

\section{Comparison between different models for p-wave spectral functions}

\begin{figure}[!htb]
    \centering
    \begin{subfigure}[t]{0.45\textwidth}
        \includegraphics[width=1\linewidth]{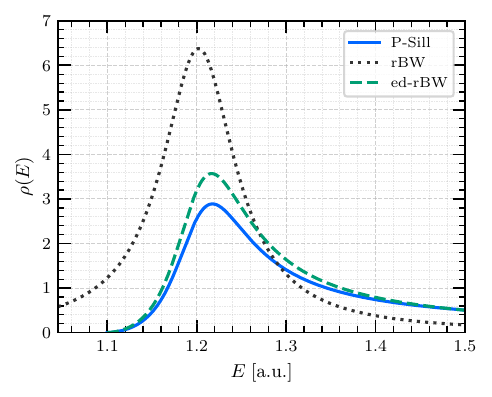}
        \caption{$\Delta (1232)^{++}$-like pole -- $E_{p} = 1.2$, $\Gamma_p = 0.1$, $E_0 = 0.9$, $E_{\mathrm{th}}=1.1$.}
        \label{fig:comparison_delta}
    \end{subfigure}
    \begin{subfigure}[t]{0.45\textwidth}
        \includegraphics[width=1\linewidth]{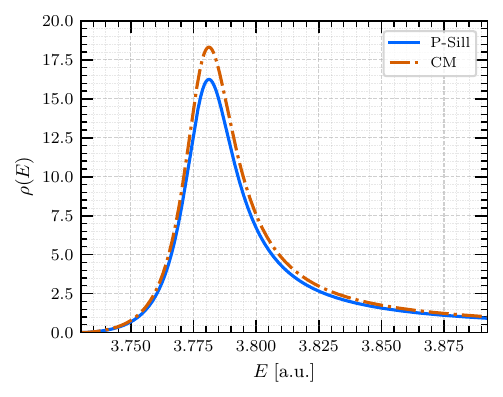}
        \caption{$\rho (770)$-like pole -- $E_{p} = 760$, $\Gamma_p = 150$, $k_0 = 50$, $E_{\mathrm{th}}=280$.}
        \label{fig:comparison_psi}
    \end{subfigure}
    \begin{subfigure}[t]{0.45\textwidth}
        \includegraphics[width=1\linewidth]{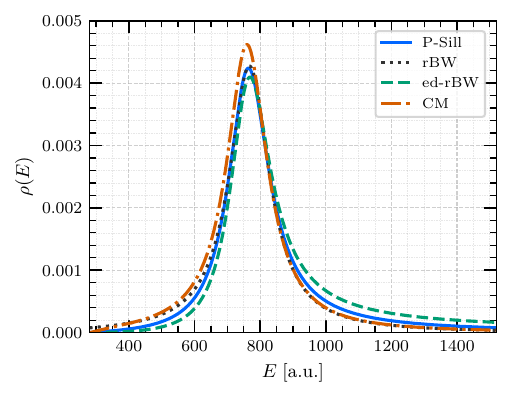}
        \caption{$\psi (3770)$-like pole -- $E_{p} = 3.779$, $\Gamma_p = 0.025$, $E_0 = 3.73$.}
        \label{fig:comparison_rho}
    \end{subfigure}
    \begin{subfigure}[t]{0.45\textwidth}
        \includegraphics[width=1\linewidth]{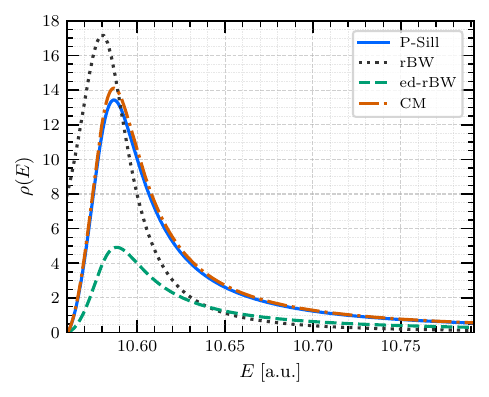}
        \caption{$\Upsilon (4S)$-like pole -- $E_{p} = 10.58$, $\Gamma_p = 0.037$, $k_0 = 0.2$, $E_{\mathrm{th}} = 10.56$.}
        \label{fig:comparison_upsilon}
    \end{subfigure}
    \caption{Comparison between p-wave Sill distribution and different models.}
    \label{fig:comparison}
\end{figure}

Finally, the p-wave Sill distribution is compared with different models for the spectral functions. Of them, the most important are: relativistic Breit-Wigner distribution, energy-dependent relativistic Breit Wigner distribution \cite{Jackson:1964zd}, and p-wave Chew-Mandelstam parametrization \cite{Hanhart:2023fud}. The strategy is simple. For a given position of the pole ($\sqrt{s_p}=E_p - i\, \Gamma_p/2$), the parameters of the spectral functions are extracted -- the procedure is not described in detail here. Next, different models corresponding to the same pole are visualised in the same plot -- see Fig. \ref{fig:comparison}. The most essential features of the models considered here are presented in Table \ref{tab:models}.

\begin{table}[!htb]
    \centering
    \renewcommand{\arraystretch}{1.5}
    \caption{Model functions employed in the analysis}
    \footnotesize
    \begin{tabular}{C{3.5cm}|C{5cm}|C{2cm}|C{3cm}}
    \hline
         Model & Self-energy & Parameters & Comments \\\hline
         relativistic Breit-Wigner (rBW) & $\Pi (s) = i M_{\mathrm{rBW}} \Gamma _{\mathrm{rBW}}$ & $M_{\mathrm{rBW}}$, $\Gamma _{\mathrm{rBW}}$ & Extends below threshold ($s_{\mathrm{th}}$), normalized to unity; \\\hline
         energy-dependent relativistic Breit-Wigner (ed-rBW) & $\Pi (s) = i \Gamma _{\mathrm{rBW}}\frac{M_{\mathrm{rBW}}^2}{\sqrt{s}} \left[ \frac{k(s)}{k(M_{\mathrm{rBW}}^2)} \right]^3$ & $M_{\mathrm{rBW}}$, $\Gamma _{\mathrm{rBW}}$, $m_A$, $m_B$ & Function is not normalised. The integral diverges logarithmically; \\\hline
         p-wave Chew-Mandelstam parametrization (CM) & $\Im [\Pi (s)] = \frac{g^2}{8 \pi \sqrt{s}}\frac{k^3(s)}{k^2(s) + k_0^2}$; for details, see Refs. \cite{ParticleDataGroup:2026mpi,Hanhart:2023fud} & $M_{\mathrm{CM}}$, $g$, $s_{\mathrm{th}} = 4m_A^2$, $k_0$ & Proper propagator structure; function normalised to unity;  \\\hline
         p-wave Sill distribution (p-Sill) & See Eqs. (\ref{eq:self-energy_function_imaginary_part})-(\ref{eq:self-energy_real_part}); $\ell =1 $; Full spectral function is described by Eq. (\ref{eq:p_wave_Sill_distribution}) & $M_{\mathrm{Sill}}$, $\widetilde{\Gamma}$, $s_{\mathrm{th}}$, $s_0 = s_{\mathrm{th}} - 4k_0^2 $ & Proper propagator structure, function normalised to unity;  \\\hline
    \end{tabular}
    \label{tab:models}
\end{table}

\medskip
\noindent In the presented form, the p-wave Chew-Mandelstam parametrization is restricted to the case with $m_A=m_B$. Thus, it is not employed for $\Delta (1232)^{++}$-like pole position. On the other hand, for the remaining examples, one may see that p-wave Sill is actually quite consistent with this model. In many cases, both parametrizations predict surprisingly similar shapes of the spectral functions. However, since p-wave Sill converges slower, around the peak they differ by a constant factor. Importantly, the purpose of this section is to present numerical differences between the presented approaches. Hence, the choice of pole parameters is illustrative, and the results should not be regarded as a complete description of these resonances. 

\section{Conclusions}
The Sill distribution can be successfully extended to higher partial waves. The corresponding spectral functions are properly normalised. This formalism ensures proper threshold behaviour that is controlled by the additional parameter $s_0$/$E_0$. Moreover, the parameter $M_{\mathrm{Sill}}$ is typically interpreted as the maximum of the distribution, while $\widetilde{\Gamma}$ corresponds to the asymptotic decay width at large energies. The relatively simple analytical structure of the model facilitates its application to experimental analyses.
\label{sec-concl}

\bigskip
\noindent
{\small\itshape Acknowledgements.} 
The author would like to thank F. Giacosa (collaborator on the related work \cite{Kyziol:2026cjo}), V.~Mantovani-Sarti, V. Shastry, and C. Hanhart for stimulating discussions.

\bibliographystyle{elsarticle-num}
\bibliography{references}

@article{Giacosa:2023xti,
    author = "Giacosa, Francesco and Shastry, Vanamali",
    title = "{Sill distribution: Genesis and salient features}",
    eprint = "2310.06346",
    archivePrefix = "arXiv",
    primaryClass = "hep-ph",
    doi = "10.1393/ncc/i2024-24186-8",
    journal = "Nuovo Cim. C",
    volume = "47",
    number = "4",
    pages = "186",
    year = "2024"
}

@article{Giacosa:2021mbz,
    author = "Giacosa, Francesco and Okopi{\'n}ska, Anna and Shastry, Vanamali",
    title = "{A simple alternative to the relativistic Breit{\textendash}Wigner distribution}",
    eprint = "2106.03749",
    archivePrefix = "arXiv",
    primaryClass = "hep-ph",
    doi = "10.1140/epja/s10050-021-00641-2",
    journal = "Eur. Phys. J. A",
    volume = "57",
    number = "12",
    pages = "336",
    year = "2021"
}

@article{Zhou:2020vnz,
    author = "Zhou, Zhi-Yong and Xiao, Zhiguang",
    title = "{Relativistic Friedrichs{\textendash}Lee model and quark-pair creation model}",
    eprint = "2008.02684",
    archivePrefix = "arXiv",
    primaryClass = "hep-ph",
    reportNumber = "USTC-ICTS/PCFT-20-24",
    doi = "10.1140/epjc/s10052-020-08752-8",
    journal = "Eur. Phys. J. C",
    volume = "80",
    number = "12",
    pages = "1191",
    year = "2020"
}

@article{Wigner:1948zz,
    author = "Wigner, Eugene P.",
    title = "{On the Behavior of Cross Sections Near Thresholds}",
    doi = "10.1103/PhysRev.73.1002",
    journal = "Phys. Rev.",
    volume = "73",
    pages = "1002--1009",
    year = "1948"
}

@article{deL.Kronig:26,
author = {R. de L. Kronig},
journal = {J. Opt. Soc. Am.},
number = {6},
pages = {547--557},
publisher = {Optica Publishing Group},
title = {On the Theory of Dispersion of {X}-Rays},
volume = {12},
month = {Jun},
year = {1926},
url = {https://opg.optica.org/abstract.cfm?URI=josa-12-6-547},
doi = {10.1364/JOSA.12.000547},
}

@article{ghirardi,
    author = {Fonda, L. and Ghirardi, G.C. and Rimini, A.},
    title = {Decay theory of unstable quantum states},
    journal = {Rep. Prog. Phys.},
    year = {1978},
    volume={41},
    pages={587--631},
    doi={10.1088/0034-4885/41/4/003}
}

@article{Breit:1936zzb,
    author = "Breit, G. and Wigner, E.",
    title = "{Capture of Slow Neutrons}",
    doi = "10.1103/PhysRev.49.519",
    journal = "Phys. Rev.",
    volume = "49",
    pages = "519--531",
    year = "1936"
}

@article{friedrichs1948,
    author = {Friedrichs, K. O.},
    title = {On the perturbation of continuous spectra},
    journal = {Communications on Pure and Applied Mathematics},
    volume = {1},
    number = {4},
    pages = {361-406},
    doi = {10.1002/cpa.3160010404},
    year = {1948}
}

@article{Lee:1954iq,
    author = "Lee, T. D.",
    editor = "Feinberg, G.",
    title = "{Some Special Examples in Renormalizable Field Theory}",
    doi = "10.1103/PhysRev.95.1329",
    journal = "Phys. Rev.",
    volume = "95",
    pages = "1329--1334",
    year = "1954"
}

@article{Jackson:1964zd,
    author = "Jackson, John David",
    title = "{Remarks on the phenomenological analysis of resonances}",
    doi = "10.1007/BF02750563",
    journal = "Nuovo Cim.",
    volume = "34",
    pages = "1644--1666",
    year = "1964"
}

@book{Sakurai_Napolitano_2020, 
    place={Cambridge}, 
    edition={3}, 
    title={Modern Quantum Mechanics}, 
    publisher={Cambridge University Press}, author={Sakurai, J. J. and Napolitano, Jim}, year={2020}
}

@article{ParticleDataGroup:2026mpi,
    author = "Takahashi, F. and others",
    collaboration = "Particle Data Group",
    title = "{Review of Particle Physics}",
    doi = "10.1142/s0217751x26300115",
    journal = "Int. J. Mod. Phys. A",
    volume = "41",
    number = "22",
    pages = "2630011",
    year = "2026"
}

@article{Winney_Sill_theory,
  title = {{$XYZ$} spectroscopy at electron-hadron facilities. {II.} Semi-inclusive processes with pion exchange},
  author = {Winney, D. and Pilloni, A. and Mathieu, V. and Blin, A. N. Hiller and Albaladejo, M. and Smith, W. A. and Szczepaniak, A.},
  collaboration = {Joint Physics Analysis Center},
  journal = {Phys. Rev. D},
  volume = {106},
  issue = {9},
  pages = {094009},
  numpages = {13},
  year = {2022},
  month = {Nov},
  publisher = {American Physical Society},
  doi = {10.1103/PhysRevD.106.094009},
  url = {https://link.aps.org/doi/10.1103/PhysRevD.106.094009}
}

@article{valentina_Sill_theory,
  title = {Constraining the low-energy {$S=\ensuremath{-}2$} meson-baryon interaction with two-particle correlations},
  author = {Mantovani Sarti, V. and Feijoo, A. and Vida{\~n}a, I. and Ramos, A. and Giacosa, F. and Hyodo, T. and Kamiya, Y.},
  journal = {Phys. Rev. D},
  volume = {110},
  issue = {1},
  pages = {L011505},
  numpages = {8},
  year = {2024},
  month = {Jul},
  publisher = {American Physical Society},
  doi = {10.1103/PhysRevD.110.L011505},
  url = {https://link.aps.org/doi/10.1103/PhysRevD.110.L011505}
}

@article{Yildirim:2023znd_Sill_theory,
    author = "Y{\i}ld{\i}r{\i}m, Duygu",
    title = "{Spin partners of the $B^{(*)}\bar{B}^{(*)}$ resonances with a different approach than the Breit{\textendash}Wigner parameterization}",
    eprint = "2306.12403",
    archivePrefix = "arXiv",
    primaryClass = "hep-ph",
    doi = "10.1140/epja/s10050-023-01061-0",
    journal = "Eur. Phys. J. A",
    volume = "59",
    number = "7",
    pages = "148",
    year = "2023"
}

@article{ALICE:2025aur,
    author = "Acharya, Shreyasi and others",
    collaboration = "ALICE",
    title = "{Investigating the $\mathbf {\text {p--}\uppi ^{\pm }}$ and $\mathbf {\text {p--p--}\uppi ^{\pm }}$ dynamics with femtoscopy in pp collisions at $\mathbf {\sqrt{\textit{s}}=13}$~TeV}",
    eprint = "2502.20200",
    archivePrefix = "arXiv",
    primaryClass = "nucl-ex",
    reportNumber = "CERN-EP-2025-034",
    doi = "10.1140/epja/s10050-025-01615-4",
    journal = "Eur. Phys. J. A",
    volume = "61",
    number = "8",
    pages = "194",
    year = "2025"
}

@article{ALICE:2025byl,
    author = "Acharya, S. and others",
    collaboration = "ALICE",
    title = "{Observation of deuteron and antideuteron formation from resonance-decay nucleons}",
    eprint = "2504.02393",
    archivePrefix = "arXiv",
    primaryClass = "nucl-ex",
    reportNumber = "CERN-EP-2025-081",
    doi = "10.1038/s41586-025-09775-5",
    journal = "Nature",
    volume = "648",
    number = "8093",
    pages = "306--311",
    year = "2025"
}

@article{NA61SHINE:2023azp,
    author = "Adhikary, H. and others",
    collaboration = "NA61/SHINE",
    title = "{Evidence of isospin-symmetry violation in high-energy collisions of atomic nuclei}",
    eprint = "2312.06572",
    archivePrefix = "arXiv",
    primaryClass = "nucl-ex",
    reportNumber = "CERN-EP-2023-283",
    doi = "10.1038/s41467-025-57234-6",
    journal = "Nature Commun.",
    volume = "16",
    number = "1",
    pages = "2849",
    year = "2025"
}

@article{Baru:2004xg,
    author = "Baru, V. and Haidenbauer, J. and Hanhart, C. and Kudryavtsev, Alexander Evgenyevich and Meissner, Ulf-G.",
    title = "{Flatte-like distributions and the a(0)(980) / f(0)(980) mesons}",
    eprint = "nucl-th/0410099",
    archivePrefix = "arXiv",
    reportNumber = "FZJ-IKP-TH-2004-19, HISKP-TH-04-22",
    doi = "10.1140/epja/i2004-10105-x",
    journal = "Eur. Phys. J. A",
    volume = "23",
    pages = "523--533",
    year = "2005"
}

@article{FLATTE1976228,
title = {On the nature of 0+ mesons},
journal = {Phys. Lett. B},
volume = {63},
number = {2},
pages = {228-230},
year = {1976},
issn = {0370-2693},
doi = {10.1016/0370-2693(76)90655-9},
url = {https://www.sciencedirect.com/science/article/pii/0370269376906559},
author = {S.M. Flatté}
}

@article{Kyziol:2026cjo,
    author = "Kyzio{\l}, Krzysztof and Giacosa, Francesco",
    title = "{The Sill distribution for all partial waves}",
    eprint = "2610.20975",
    archivePrefix = "arXiv",
    primaryClass = "hep-ph",
    month = "10",
    year = "2026"
}

@article{Giacosa:2021hgl,
    author = "Giacosa, Francesco",
    title = "{Multichannel decay law}",
    eprint = "2108.07838",
    archivePrefix = "arXiv",
    primaryClass = "quant-ph",
    doi = "10.1016/j.physletb.2022.137200",
    journal = "Phys. Lett. B",
    volume = "831",
    pages = "137200",
    year = "2022"
}

@article{Hanhart:2023fud,
    author = {Hanhart, Christoph and K{\"u}rten, Stephan and Reboud, M{\'e}ril and van Dyk, Danny},
    title = "{Analysis of the ${\psi (3770)}$ resonance in line with unitarity and analyticity constraints}",
    eprint = "2312.00619",
    archivePrefix = "arXiv",
    primaryClass = "hep-ph",
    reportNumber = "EOS-2023-02, IPPP/23/67, P3H-23-091, SI-HEP-2023-26, TUM-HEP-1480/23",
    doi = "10.1140/epjc/s10052-024-12785-8",
    journal = "Eur. Phys. J. C",
    volume = "84",
    number = "5",
    pages = "483",
    year = "2024"
}

@book{Blatt:1952ije,
    author = "Blatt, John Markus and Weisskopf, Victor Frederick",
    title = "{Theoretical nuclear physics}",
    doi = "10.1007/978-1-4612-9959-2",
    isbn = "978-0-471-08019-0",
    publisher = "Springer",
    address = "New York",
    year = "1952"
}

@article{Hippel:PhysRevD.5.624,
  title = {Centrifugal-Barrier Effects in Resonance Partial Decay Widths, Shapes, and Production Amplitudes},
  author = {von Hippel, Frank and Quigg, C.},
  journal = {Phys. Rev. D},
  volume = {5},
  issue = {3},
  pages = {624--638},
  numpages = {0},
  year = {1972},
  month = {Feb},
  publisher = {American Physical Society},
  doi = {10.1103/PhysRevD.5.624},
  url = {https://link.aps.org/doi/10.1103/PhysRevD.5.624}
}

\end{document}